\documentclass[journal]{IEEEtran}
\IEEEoverridecommandlockouts
\usepackage{cite}
\usepackage{amsmath,amssymb,amsfonts}
\usepackage{algorithmic}
\usepackage{graphicx}
\usepackage{textcomp}
\usepackage{siunitx}
\usepackage{multirow}
\usepackage{graphicx}
\usepackage{subcaption}
\usepackage{xcolor}

\def\BibTeX{{\rm B\kern-.05em{\sc i\kern-.025em b}\kern-.08em
    T\kern-.1667em\lower.7ex\hbox{E}\kern-.125emX}}
\begin{document}

\title{Investigation of Single Event Transients on Monolithic 3D Integration Technology}

\author{
\IEEEauthorblockN{
Sakila~Alam\IEEEauthorrefmark{1}, ~\IEEEmembership{Member,~IEEE}
Emre~Salman\IEEEauthorrefmark{2}, ~\IEEEmembership{Senior Member,~IEEE}
}

\IEEEauthorblockA{
\IEEEauthorrefmark{1}
Cadence Design Systems
\\
Email: sakila@cadence.com
}

\IEEEauthorblockA{
\IEEEauthorrefmark{2}
Department of Electrical and Computer Engineering,
Stony Brook University, Stony Brook, NY 11794, USA
\\
Email: emre.salman@stonybrook.edu
}
}

\maketitle

\begin{abstract}

This paper investigates the impact of heavy ion radiation on metal oxide semiconductor (MOS) devices within emerging monolithic 3D integration technology. Through TCAD simulations, we analyze the impact of heavy ion radiation on both a traditional 2D CMOS inverter and a monolithic 3D integrated CMOS inverter. Our results demonstrate that monolithic 3D inverter exhibits greater resilience to radiation compared to the 2D inverter due their smaller silicon thickness within the top tier. Reduced silicon thickness reduces the electron-hole pairs generated due to heavy ions. According to TCAD simulation results, the output voltage spike due to radiation is approximately 77\% higher for a 2D inverter compared to the monolithic 3D inverter. For a higher energy particle, the generated voltage spike at the output of the 2D inverter is 130\% higher. The current density along the transistor channel due to radiation is also 160\% higher for the 2D inverter. The effect of different incident angles is also investigated.

%This research provides valuable insights for the development of radiation-hardened electronic systems, essential for space exploration and critical infrastructure. 

\end{abstract}

\vspace{-.5pc}
\begin{IEEEkeywords}
Single event transients (SETs), heavy ion, monolithic 3D integrated circuits, TCAD simulations.
\end{IEEEkeywords}
%\begin{IEEEkeywords}

%\end{IEEEkeywords}
%\vspace{-1.5pc}
\section{Introduction}

% Add a sentence of two about the limitations of traditional 2D technologies, conventional scaling. 

\begin{figure}%[h]
\centering
\includegraphics[width=21pc]{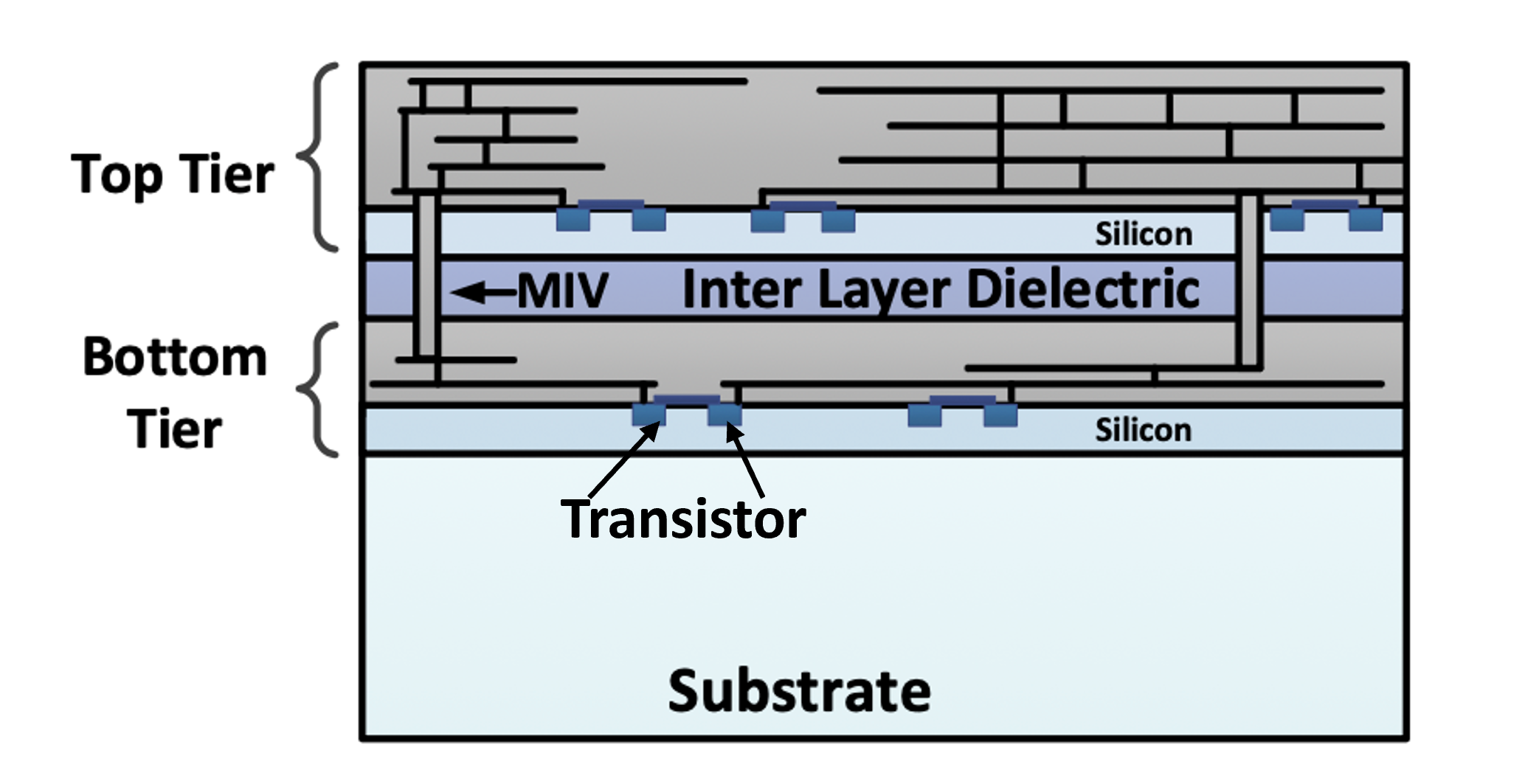}

\caption{Monolithic 3D integration where multiple device layers are sequentially fabricated above a single substrate.}\label{MIV}
%\vspace{-1pc}
\end{figure}

Traditional planar (i.e. 2D) technologies face fundamental challenges in achieving higher device density by scaling the transistor dimensions. Monolithic 3D (M3D) integrated circuits (ICs) revolutionize device integration by providing dense vertical interconnects that rival the size of on-chip metal vias~\cite{brunet2016first,dhananjay2021monolithic}. Additionally, M3D ICs facilitate the seamless integration of heterogeneous (multiple technology nodes) mixed signal integration (i.e. carbon nanotubes, resistive memory)~\cite{murali2021heterogeneous}, further expanding the versatility and efficiency of ICs. In M3D vertical integration, multiple transistor layers are sequentially fabricated on a single substrate, as depicted in Fig.~\ref{MIV}. Thus, unlike other vertical integration technologies such as through silicon via (TSV) based 3D integration~\cite{shen2017three}, M3D integration achieves significantly higher density and greater communication bandwidth between on-chip devices such as compute cores and memory. Due to these advantages, M3D ICs have recently received significant attention~\cite{li2021monolithic, li2023monolithic}. 

Despite a large number of recent studies on M3D process/technology and design-level issues, the radiation characteristics of M3D technology have not received much attention. Radiation effects such as single event upsets (SEUs), single event transients (SETs), and single event burnouts (SEBs) affect device operation and reliability~\cite{kaushal2012radiation,gaul2019integrated}. 
For example, heavy ions create electron-hole pairs within the device.  A portion of these electron-hole pairs undergoes recombination, while the remaining pairs are captured by the electric field within the target device and converted into a current pulse.  If the induced current pulse is of sufficient amplitude and duration, it may either cause a bit flip or may propagate throughout a combinational circuit and can cause a voltage pulse to be generated at the output of a gate~\cite{zerarka2017tcad}.

In previous research, the effects of radiation were analyzed for a variety of technologies such as FDSOI (Fully Depleted Silicon on Insulator), FinFET technology, and classical CMOS technology~\cite{hubert2015scaling}. Radiation effects on GaN transistor based power devices were also investigated~\cite{zerarka2017tcad}. The effects of radiation on emerging integration technologies such as M3D, however, have not received much attention. In this paper, we perform TCAD simulations to explore the effects of heavy ions on a 50nm CMOS inverter built in both traditional 2D and emerging M3D technologies. We investigate the voltage spike generated at the output and the spatial current density generated along the device channel. 

The rest of the paper is organized as follows. Brief background information on monolithic 3D technology is provided in Section~\ref{sec:Background}. TCAD simulation setup is discussed in Section~\ref{sec:proposed}. Simulation results illustrating the characteristics of SETs are presented in Section~\ref{sec:outputvoltage}. Finally, the paper is concluded in Section~\ref{sec:conclusion}.

\vspace{-0.8pc}
\section{Background on Monolithic 3D Technology}
\label{sec:Background}
% Describe monolithic 3D process (how you can sequentially fabricate muiltiple transistor layers on a single subsytate), what are the advantageous compared to 2D and also TSV-based 3D, describing why this is a promising technology. Especially for data centric applications like AI. (high bandwidth communication with memory). 
In M3D technology, after forming the first tier of transistors and metal layers, an interlayer dielectric (ILD) with a thickness in the range of tens of nanometers is formed~\cite{brunet2016first,yan2018mono3d}. Then, another layer of transistors are formed via techniques such as laser beam re-crystallization~\cite{kunio1989three}, followed by metallization layers, as depicted in Fig.~\ref{MIV}. Transistors located within different tiers are interconnected with monolithic inter-tier vias (MIVs) that have similar size as the conventional metal vias. If each device layer consists of only one type of transistor, the manufacturing steps associated with well formation and ion implantation are relatively easier~\cite{hayashi1991three}. 

Due to significantly high device density and unprecedented on-chip communication bandwidth, M3D technology is expected to enhance the performance of popular AI workloads that are highly data-centric. Considering the growing use of AI/ML techniques in space applications, it is important to better understand the radiation effects in M3D technology.

\section{TCAD Simulation Setup}
\label{sec:proposed}

In this study, we simulated single event transients on both M3D integrated CMOS inverter and conventional 2D CMOS inverter using the Sentaurus TCAD tool~\cite{sentaurus_device_guide}. For both cases, the channel length of the transistors were 50nm with a supply voltage of 1V. We utilized a Gaussian doping profile with a concentration of $1.5 \times 10^{18} \, \text{cm}^{-3}$ in the drain and drain extension regions and $1 \times 10^{20} \, \text{cm}^{-3}$ in the gate region of the devices. Note that for M3D implementation, the depth of the silicon layer within the top tier is equal to the depth of the doping profile (which is 0.12$\mu$m), but the height of the bottom tier substrate is 1$\mu$m. 
For the 2D inverter, the substrate height is 1$\mu$m. 

Impact ionization, heavy ion charge density and electric field models of the tool~\cite{sentaurus_device_guide} were utilized to perform device simulations. The mesh structure was defined so that the highest concentration occurs in the proximity of the $p-n$ junctions and within the drain, source, and channel regions since these are the most sensitive regions for heavy ions.

\subsection{Configuration of the 2D and M3D Inverter Gate}

\begin{figure}%[ht]
\centering
\includegraphics[width=24pc]{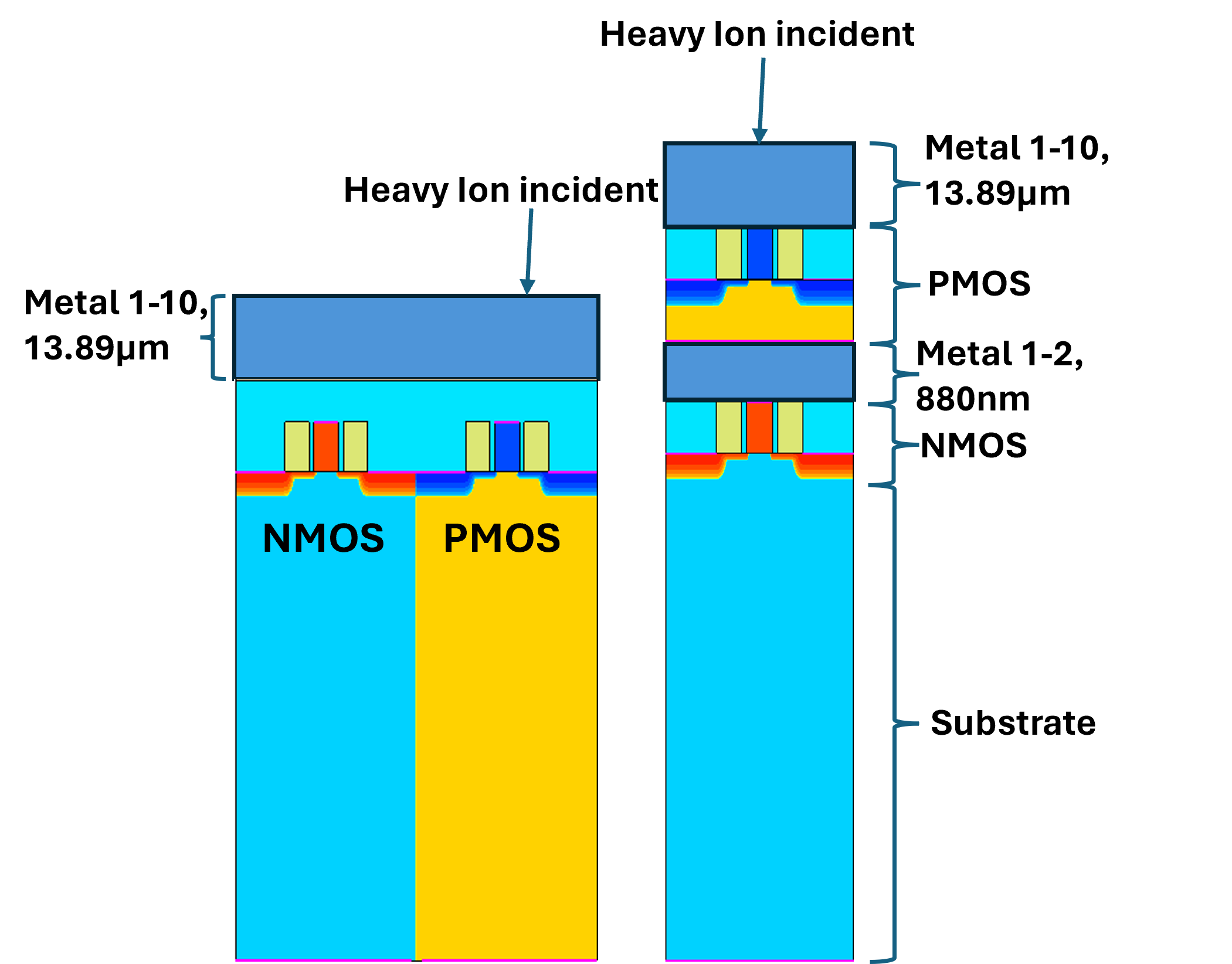}

\caption{Cross-section of the CMOS inverter gate for TCAD simulations in (a) conventional 2D technology, (b) emerging M3D technology.}\label{inverter_crossection}
%\vspace{-1pc}
\end{figure}

The conceptual cross-sections for both scenarios are shown in Fig.~\ref{inverter_crossection}. The 2D inverter consists of 50nm nMOS and pMOS devices with a channel width of 1$\mu$m. There are 10 interconnect metallization layers with $SiO_2$ as the insulator between the metals. The overall height of these metal layers is approximately 13.72$\mu$m. For the M3D inverter, the nMOS is located at the bottom tier and has two metallization layers with an overall height of 880nm, whereas the pMOS device is located at the top tier and has 10 metal layers, similar to the 2D inverter. 
These process characteristics are based on recent developments on M3D technology~\cite{dhananjay2021monolithic}.   
%Both of them has 10 metal layers with oxide layers in between them, height approximately 13.72$\mu$m on top of the inverter circuit. In Mono 3D inverter circuit inside the top tier and bottom tier there are 2 metal layers with oxide layers in between them and has a height of $880\, \text{nm}$. For this experiment for the top tier we choose PMOS and for the bottom tier we choose NMOS. Both the structure of 2D and Mono 3D inverter circuit is shown in Figure 2.   

 The effect of heavy ion on the off device was analyzed for greater impact at the output. Initially, the heavy ions were incident on the pMOS device  of the inverter when the input was at logic high (pMOS device is off). Then, the nMOS device was exposed to heavy ions when the input was at logic low. 
 
 %The inverter's transistors were configured with a logic “1" applied to their gates (Figure 3), causing the PMOS to enter an inactive state and the NMOS to be in an active state. 
 Heavy ions with a linear energy transfer (LET) value ranging from 0.1 to 0.5pC/$\mu$m, a length of 40$\mu$m, and incident angle of 85 degrees (nearly normal) were assumed for the off devices. LET quantifies the average amount of energy deposited by the ions as they pass through a medium. The spatial distribution of the LET is Gaussian shaped. The ions were aimed at the gate of the device in both the 2D and M3D inverter configurations. To replicate a practical load scenario for the target inverter, a 30fF capacitor was used at the output node.  

\section{Simulation Results}
\label{sec:outputvoltage}

\subsection{Output Voltage}
\subsubsection{pMOS is the target}
\begin{figure}%[ht]
\centering
\includegraphics[width=20pc]{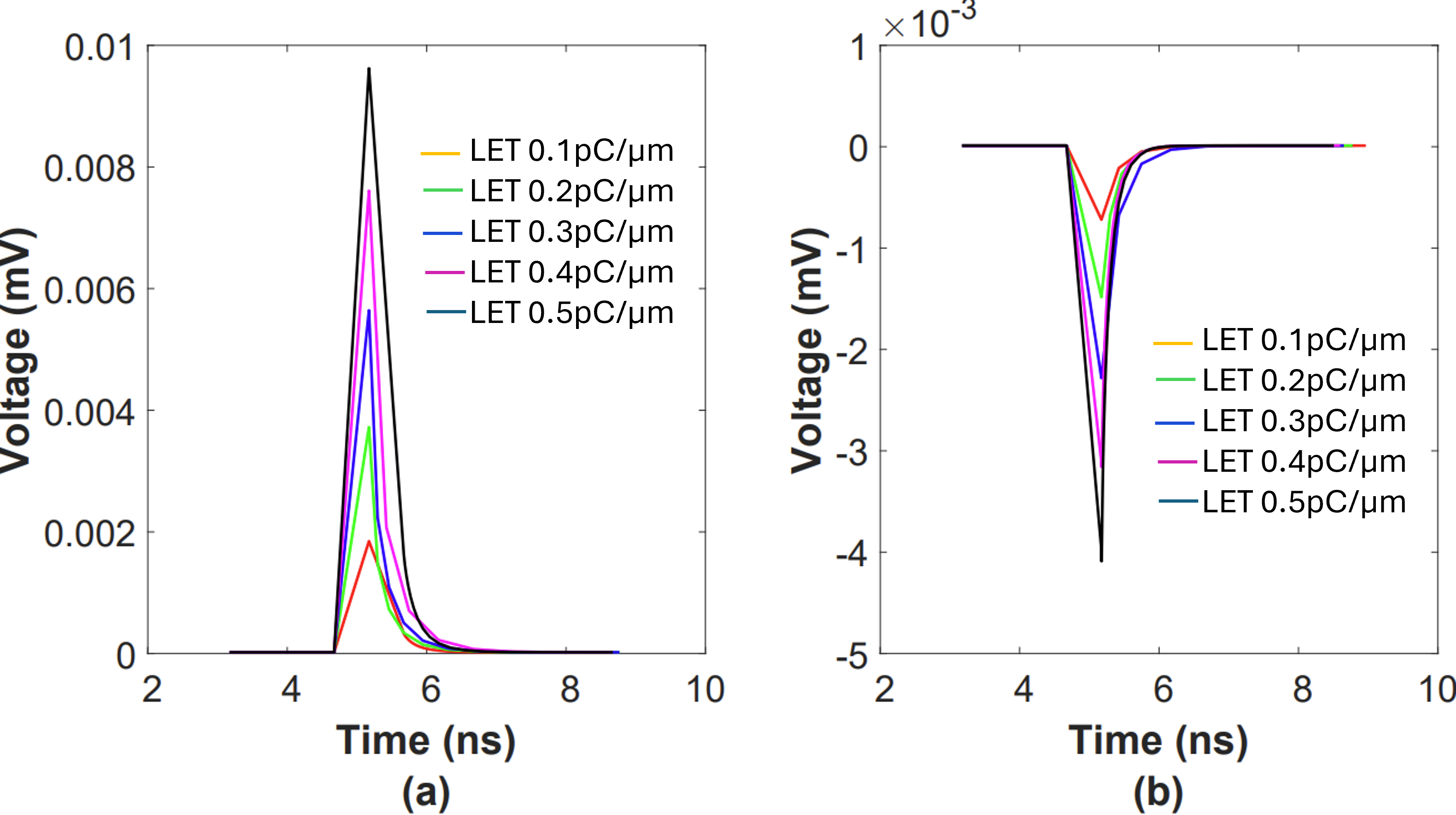}
\caption{Output voltage spike at the output due to heavy ion exposure of the pMOS device: (a) 2D inverter, (b) M3D inverter.}\label{voltage_spike}
%\vspace{-1pc}
\end{figure}

For the same amount of radiation exposure in both 2D and M3D inverters, we analyzed the effect in the output voltage. Fig.~\ref{voltage_spike} depicts the transient output voltage  for LET values ranging from 0.1pC/$\mu$m to 0.5 pC/$\mu$m.  

2D inverter exhibits higher spike than the M3D inverter for the same amount of radiation. For an LET value 0.5pC/$\mu$m, 2D inverter output exhibits a voltage spike of \(0.0095 \, \text{mV}\), whereas the M3D inverter exhibits a voltage spike of \(0.004 \, \text{mV}\), which is 2.38$\times$ less. Also note that the spike for the M3D inverter output voltage is negative. Since the nMOS and pMOS transistors are stacked in M3D technology, the heavy ion not only affects the thin silicon layer of the upper device (pMOS), but also the substrate layer where the bottom device (nMOS) is located. Since the substrate is much thicker than the silicon layer where pMOS device is located, the heavy ion creates more electron-hole pairs within the substrate than it does within the pMOS silicon layer, causing negative voltage spike at the output. Alternatively, for the 2D inverter, since the nMOS and pMOS transistors are placed side-by-side, the heavy ion primarily targets the pMOS transistor due to the incident angle.   

%Mono 3D inverter have output voltage pulse for the radiation effect in the opposite direction compared to 2D inverter circuit. In case of Mono 3D device PMOS and NMOS are stuck together on top of each other. PMOS device is very small compared to the substrate of NMOS device. Heavy ion radiation goes from smaller PMOS to bigger substrate of NMOS creating more electron hole pair in later on. NMOS device has n-channel for current flow and as the heavy ion charge generation is higher for NMOS so the amount of current flow is higher than PMOS. Thus NMOS has bigger effect on output voltage compared to PMOS. As we know \( V = \frac{E}{Q} \) and here E is total energy transfer and Q is total charge. And Q is negative for NMOS device. So the output voltage is negative. 

\begin{figure}[ht]
\centering
 \includegraphics[height=0.23\textheight, width=0.48\textwidth]{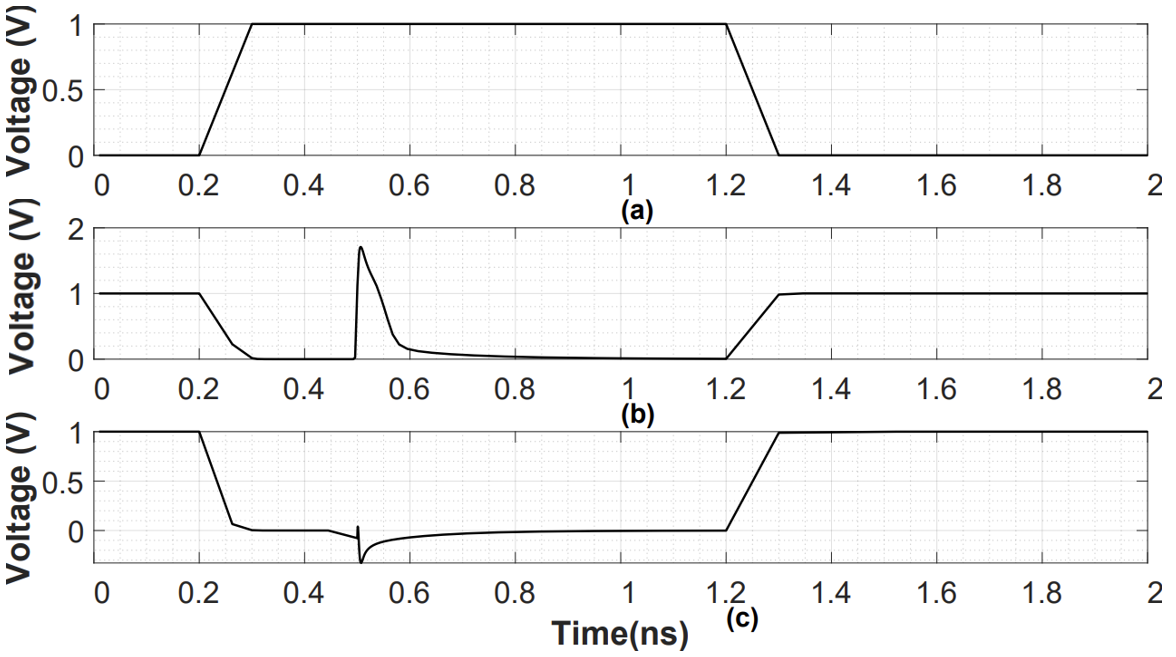}

\caption{Transient simulation results illustrating: (a) input voltage waveform of the inverters, (b) output voltage of the 2D inverter, (c) output voltage of the M3D inverter.}\label{output_voltage}
%\vspace{-1pc}
\end{figure}
%In 2D inverter both the substrate of PMOS and NMOS is of same width. Heavy ion incident on the gate of PMOS device creates most electron-hole pair in PMOS device and fewer electron hole pair in NMOS device. As the charge in PMOS device is positive so voltage pulse occurs in the positive direction.   
We also explored the impact of heavy ions with higher LET value since there are many more layers in the M3D process and our TCAD models also consider the metallization layers. Specifically, Figs.~\ref{output_voltage}(a) to (c) show the transient simulation of, respectively, input voltage, output voltage for 2D inverter, and output voltage for M3D inverter with a heavy ion LET value of 4pC/$\mu$m.  
%a length of 40 µm, characteristic radius of 3$\mu$m and an incident angle of less than 10 degrees were incident in the PMOS of the inverter circuit which is in off state at time 0.5 {n}s. 
According to these results, the output of the 2D inverter exhibits a voltage spike of up tp 1.67V with a pulse width of 0.25ns. Alternatively, the voltage spike for the M3D inverter is -0.35V with a pulse width of 0.2ns.

\subsubsection{nMOS is the target}
\begin{figure}[ht]
\centering
 \includegraphics[height=0.23\textheight, width=0.48\textwidth]{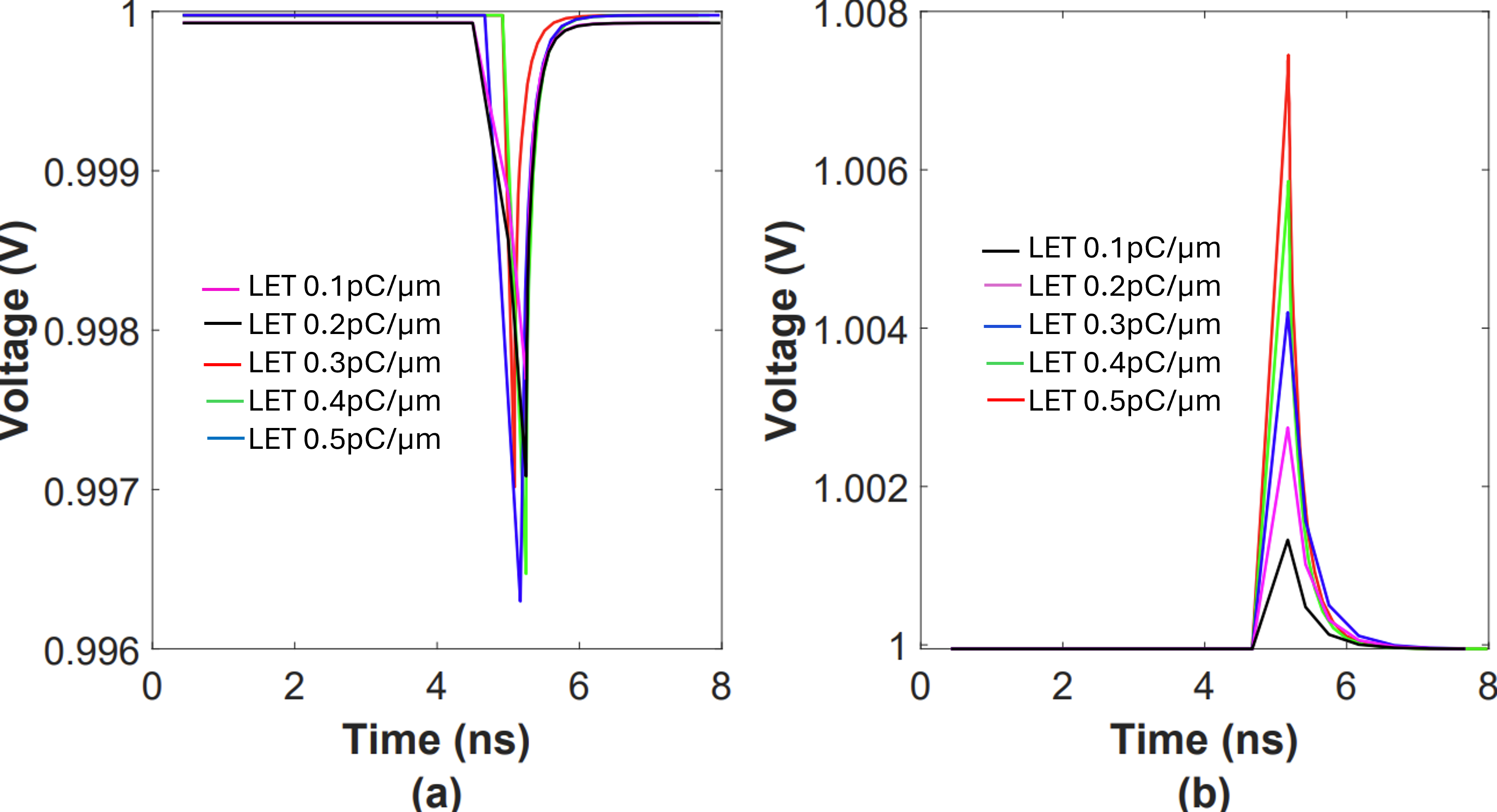}

\caption{Output voltage spike at the output due to heavy ion exposure of the nMOS device: (a) 2D inverter, (b) M3D inverter.}\label{nmosoff}
%\vspace{-1pc}
\end{figure}

In  this case, the nMOS devices of both the 2D inverter and M3D inverter are exposed to heavy ions when the input  is at logic low. The results are shown in Fig.~\ref{nmosoff}. The impact on output voltage is significantly higher for the nMOS device compared to pMOS device due to higher electron mobility, leading to higher charge-induced current flow, ultimately resulting in a higher voltage spike than for the pMOS device. The impact on M3D inverter is less, similar to the previous scenario. 
%Furthermore, the impact of radiation on NMOS is about 2x higher than the impact on PMOS.  This is attributed to the fact that the NMOS device has n-doped source and drain regions, which possess a higher electron density than the p-doped source and drain regions. Consequently, when additional electrons and holes are generated in the p-substrate by the heavy ion incident, these electrons accelerate in the n-doped drain and source (which has a higher electron density than the p-doped counterparts). This acceleration leads to a higher current flow, ultimately resulting in a higher voltage spike than that observed in the PMOS device.

%For the incident radiation ion on NMOS also 2D inverter has 2x less impact than Mono3D inverter.

%From the output graph of 2D inverter and Mono 3D inverter we can see that output voltage pulse of 2D inverter goes up to 1.67 volt when it is suppose to be 0 volt. Also it takes larger time for the output to come down to zero. Which makes the output wrong. But in case of Mono 3D inverter with the same amount of radiation effect the peak of output voltage pulse is -0.35 volt when it is suppose to be 0 volt. So Mono 3D inverter gives better resistance towards radiation tolerance.

\subsection{Impact of Incident Angle}
\label{sec:anglediff}
If the incident ion falls vertically in a device with 90$^\circ$, the ion covers maximum device width. Thus, the incident angle affects the area of the device the ion crosses. The effect of three angles (45$^\circ$, 60$^\circ$, and 85$^\circ$) on the single even transients is investigated in this subsection. The pMOS devices in both 2D and M3D are exposed to heavy ions with an LET of 0.5pC/$\mu$m when the input is at logic high.

\begin{figure}[ht]
\centering
 \includegraphics[height=0.23\textheight, width=0.48\textwidth]{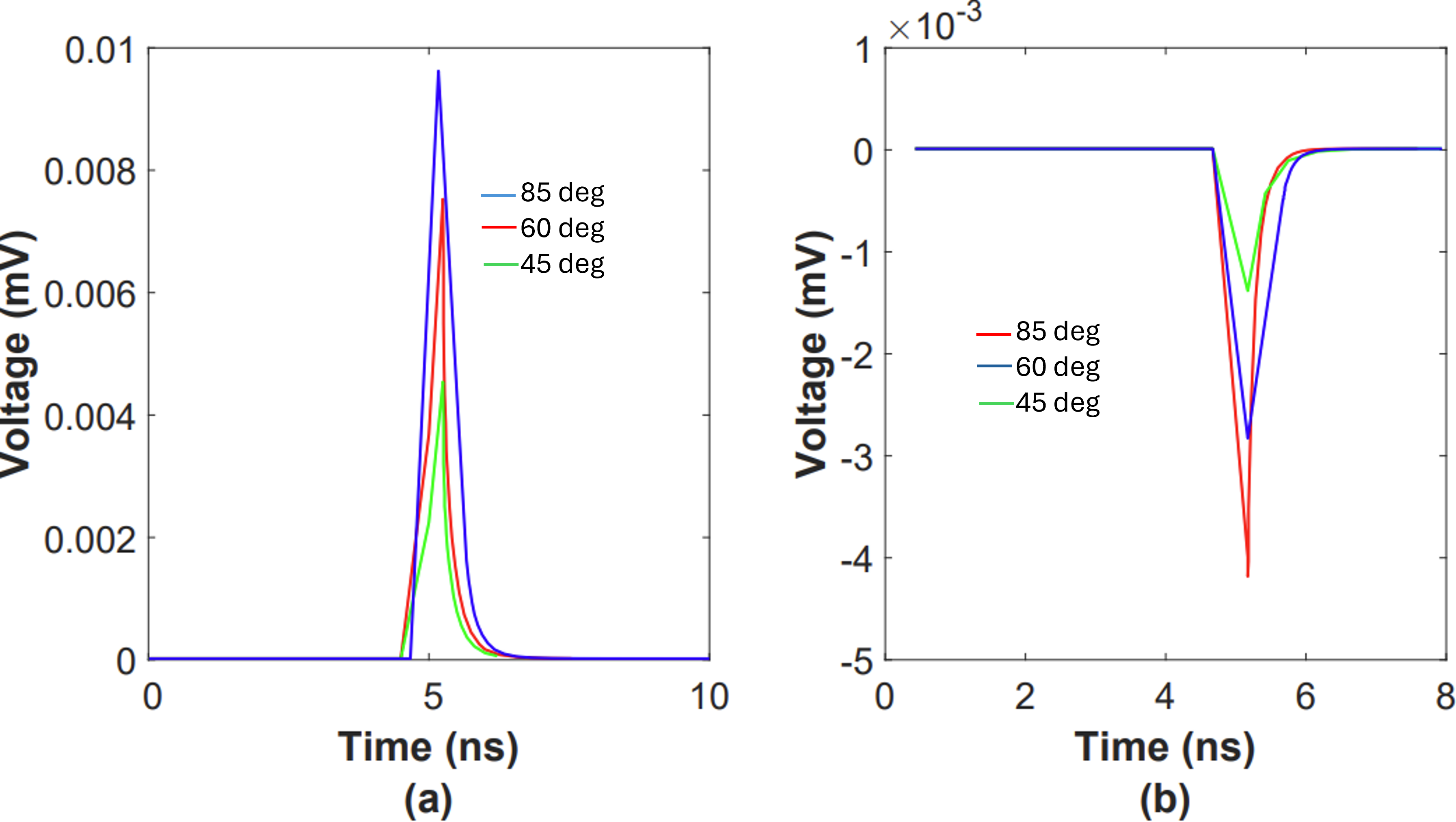}

\caption{Impact of incident angle on output voltage when pMOS devices are exposed to heavy ion: (a) 2D inverter, (b) M3D inverter.}\label{diffangle}
%\vspace{-1pc}
\end{figure}

\begin{figure}[ht]
\centering
 \includegraphics[height=0.13\textheight, width=0.48\textwidth]{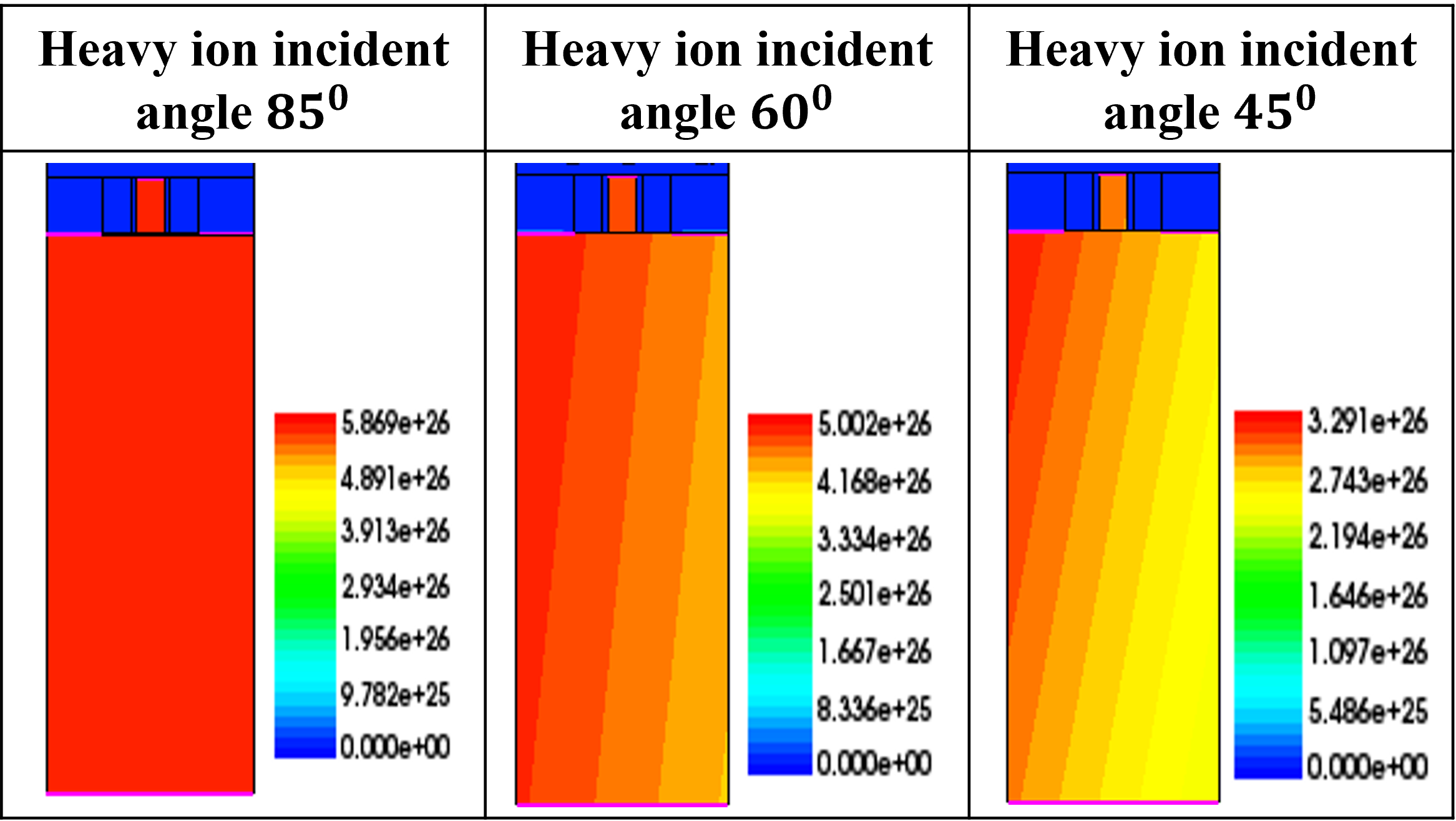}

\caption{Total charge generation throughout the device for different incident angle of the heavy ions.}\label{angle}
%\vspace{-1pc}
\end{figure}

As shown in Fig.~\ref{diffangle}, when the incident angle is 45$^\circ$, the impact on output voltage is the lowest. According to Fig.~\ref{angle},  we observe that the overall charge generation is higher (i.e. \(5.869\times 10^{26} \)) when the incident angle is 85$^\circ$ as compared to \(3.291\times 10^{26} \) when the incident angle is 45$^\circ$. 

\subsection{Total Current Density}
\label{sec:outputcurrent}

\begin{figure}%[ht]
\centering
\includegraphics[width=22pc]{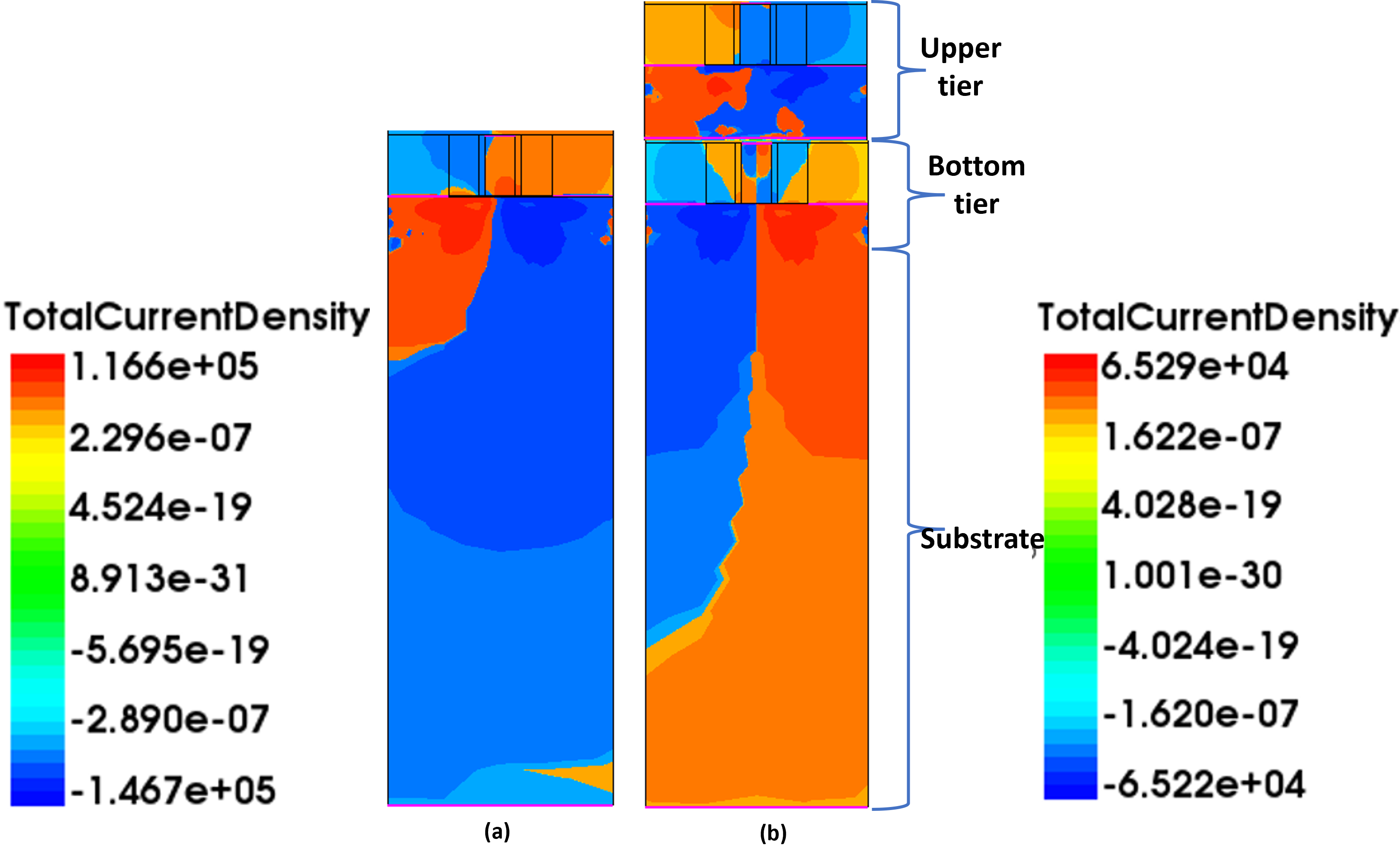}
\caption{Current density distribution with a unit of \SI{}{\ampere\per\centi\meter\squared}) and heavy ion incident with LET of 0.4pC/\textmu m: (a) 2D inverter, (b) M3D inverter.}\label{current_cross_section}
%\vspace{-1pc}
\end{figure}

We observed the effect of radiation on spatial current density along the device for both 2D and M3D integrated inverter. For this analysis, we modeled an incident heavy ion on the top surface of the off device (in this case pMOS). The ion had an LET value of 0.4pC/\textmu m with an angle 85$^\circ$. The track length of the ion is 40\textmu m with a radius of 3\textmu m. 
%This heavy ion was incident in the PMOS of both the inverter when it is in off state. 
Fig.~\ref{current_cross_section} shows the distribution of the current density for both 2D and M3D inverters. 
As expected, current density is higher along the path of the heavy ion where it hits the gate terminal of the pMOS device with an angle of approximately $85^\circ$. %So along that path current density is higher as indicated by the dark red and dark blue color for both 2D inverter and Mono3D inverter. Then the color gets faded away as it goes down along the device. As we can see from the legend 2D inverter has much higher positive and negative current than mono 3D inverter. 
For the 2D inverter, the peak positive and negative currents are, respectively, \(1.166\times 10^{5} \, \text{A/cm}^2\) and  \(-1.467\times 10^{5} \, \text{A/cm}^2\) but for the M3D inverter, it is \(6.529\times 10^{4} \, \text{A/cm}^2\) and  \(-6.522\times 10^{4} \, \text{A/cm}^2\). 

\begin{figure}%[ht]
\centering
\includegraphics[width=18pc]{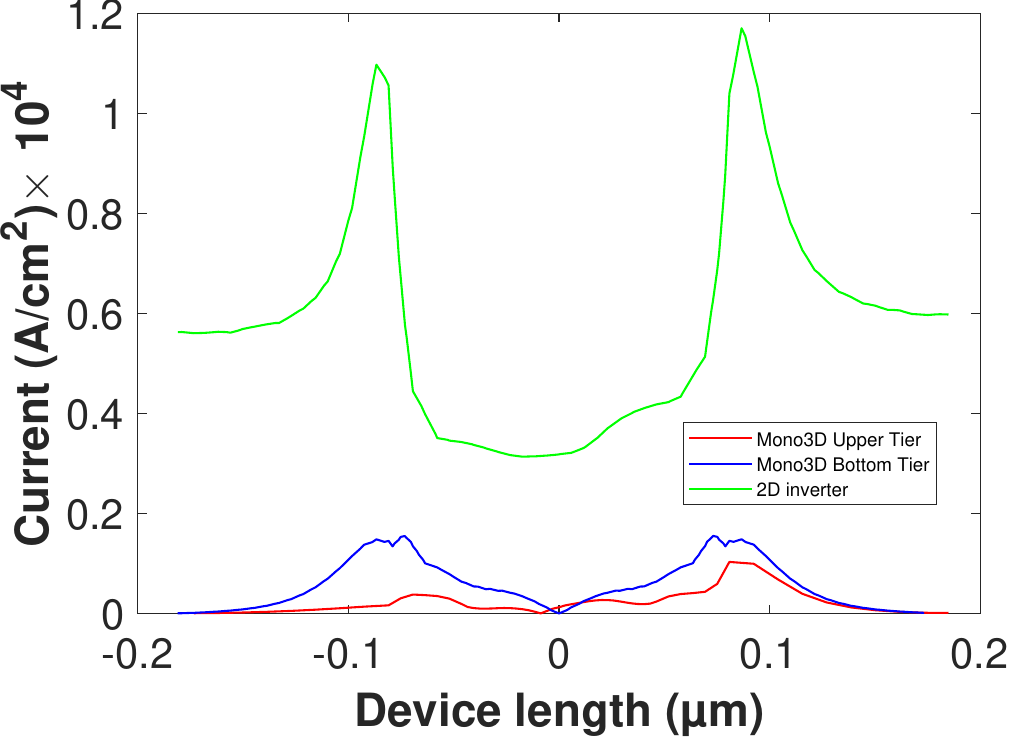}
\caption{Current density across the length of the device for an incident heavy ion with LET of 0.4pC/\textmu m.}\label{current_density}
%\vspace{-1pc}
\end{figure}

% WHAT RESULT DO YOU GET FROM THIS GRAPH, NEED TO EXPLAIN THE RESULT OF GRAPH
To illustrate further, Fig.~\ref{current_density} shows the spatial current density along the pMOS device for both cases. For the M3D inverter, current density of the bottom tier is also shown since the ion penetrates into the bottom tier and affects the current density. 
According to the results, the 2D inverter exhibits a peak current density of approximately \(1.19\times 10^{4} \, \text{A/cm}^2\) whereas the bottom tier of the M3D inverter exhibits a peak current density of \(0.19\times 10^{4} \, \text{A/cm}^2\) and the top tier of the M3D inverter exhibits a peak density of \(0.05\times 10^{4} \, \text{A/cm}^2\). Larger current density in 2D inverter is due to heavy ion reaching the thick substrate with more energy (due to fewer number of layers above), thereby generating more electron-hole pairs. Alternatively, the upper tier of the M3D inverter has a thinner silicon layer of 0.12$\mu$m, where the generated electron-hole pairs is smaller. The current density within the bottom tier of the M3D inverter is higher than the top tier (due to thicker substrate), but is still approximately 6$\times$ less than the 2D counterpart. 

%This difference can be attributed to the larger substrate in the 2D inverter, providing more space for heavy ions to generate electron-hole pairs, thereby contributing to the elevated current density. 
%In contrast, the Mono 3D inverter's upper-tier substrate has a narrow width of 0.12 µm, significantly smaller than the 2D inverter substrate and the bottom-tier substrate of the Mono 3D inverter (1 µm). Consequently, the limited silicon substrate in the upper tier hinders the creation of electron-hole pairs by heavy ions. Furthermore, as the heavy ion progresses towards the bottom tier, it loses energy, resulting in the bottom tier, despite its larger substrate, producing fewer electron-hole pairs compared to the 2D inverter circuit.

%\vspace{-1.75pc}

\section{Conclusion}
\label{sec:conclusion}

Single event transients were explored for the emerging monolithic 3D integration process. Monolithic 3D is a promising technology where more than one device layer is fabricated on a single substrate. A CMOS inverter on a conventional 2D and M3D technology was simulated using a TCAD tool. The generated voltage spike at the output of the inverter was analyzed under heavy ion radiation with different LET values. Impact on both nMOS and pMOS devices was demonstrated. The effect of different incident angles was also investigated. The spatial current distribution along the device was also simulated. It is shown that heavy ions have less impact on devices within the M3D process, particularly for the top tier where the thickness of the silicon is less.   

% Our study explains the dynamics of heavy ion impact on semiconductor devices, specifically comparing the resilience of mono 3D and 2D inverters. Notably, the mono 3D inverter has more radiation adaptability than 2D inverter. This research contributes valuable insights toward the development of radiation-hardened electronic systems, crucial for advancing space exploration and fortifying critical infrastructure. Future works will be focused on simulating the 3D circuit for the same amount of heavy ion and same transitor width. 

%To further enhance the power efficiency of the proposed topology, additional switching frequencies (more than two) can be added for coarse regulation. In the second implementation described in Chapter 3, the regulator operates at two switching frequencies of 100 MHz (optimized for 30 mA of load current) and 400 MHz (optimized for 80 mA of load current). If an additional switching frequency of 200 MHz is introduced for 60 mA of load current, the power efficiency increases (above 70\%) for a larger range of load current, as illustrated in Fig.~\ref{futurework}. However, as the number of switching frequencies increases, the complexity of the circuit also increases. Thus, it is important to determine the optimum number of switching frequencies based on the required design objectives. 

%power consumption of all implementations with varying power delivery networks. Furthermore, the effect of number of MIVs on both ground bounce and power supply noise is established. 

%\newpage
\bibliographystyle{IEEEtran}
\bibliography{Bibliography}

% \begin{thebibliography}{00}
% \bibitem{b1} G. Eason, B. Noble, and I. N. Sneddon, ``On certain integrals of Lipschitz-Hankel type involving products of Bessel functions,'' Phil. Trans. Roy. Soc. London, vol. A247, pp. 529--551, April 1955.
% \bibitem{b2} J. Clerk Maxwell, A Treatise on Electricity and Magnetism, 3rd ed., vol. 2. Oxford: Clarendon, 1892, pp.68--73.
% \bibitem{b3} I. S. Jacobs and C. P. Bean, ``Fine particles, thin films and exchange anisotropy,'' in Magnetism, vol. III, G. T. Rado and H. Suhl, Eds. New York: Academic, 1963, pp. 271--350.
% \bibitem{b4} K. Elissa, ``Title of paper if known,'' unpublished.
% \bibitem{b5} R. Nicole, ``Title of paper with only first word capitalized,'' J. Name Stand. Abbrev., in press.
% \bibitem{b6} Y. Yorozu, M. Hirano, K. Oka, and Y. Tagawa, ``Electron spectroscopy studies on magneto-optical media and plastic substrate interface,'' IEEE Transl. J. Magn. Japan, vol. 2, pp. 740--741, August 1987 [Digests 9th Annual Conf. Magnetics Japan, p. 301, 1982].
% \bibitem{b7} M. Young, The Technical Writer's Handbook. Mill Valley, CA: University Science, 1989.
% \end{thebibliography}
% % \vspace{12pt}

\end{document}